\documentclass[letter]{aa}

\usepackage{graphicx}
\usepackage{txfonts}
\usepackage[colorlinks=true,allcolors=blue]{hyperref}
\makeatletter
\renewcommand*\aa@pageof{, page \thepage{} of \pageref*{LastPage}}
\makeatother

\newcommand{\gaia}{\textit{Gaia}\xspace}
\newcommand{\uas}{\ensuremath{\mu\mathrm{as}}\xspace}
\newcommand{\uasyr}{\ensuremath{\mu\mathrm{as\,yr^{-1}}}\xspace}
\newcommand{\dra}{\ensuremath{\Delta\alpha^*}\xspace}
\newcommand{\ddec}{\ensuremath{\Delta\delta}\xspace}

\begin{document}

   \title{Testing the temporal stability of the optical--radio celestial reference frame tie with \textit{Gaia} DR4 and VLBI time series}
   \titlerunning{Temporal stability of the \textit{Gaia} DR4--VLBI reference frame tie}

      \author{Qiqi Wu\inst{1}
        \and Shilong Liao\inst{1,2}\fnmsep\thanks{Corresponding author, \email{shilongliao@shao.ac.cn}}
        \and Qi Xu\inst{1,2}
        \and Ye Ding\inst{1,2}
        \and Keyu Zhu\inst{1,2}
        \and Shangyu Wen\inst{1,2}
        \and Zhaoxiang Qi\inst{1,2}\fnmsep\thanks{Corresponding author, \email{zxqi@shao.ac.cn}}
        }

   \institute{{Shanghai Astronomical Observatory, Chinese Academy of Sciences, Shanghai 200030, China.}
         \and{University of Chinese Academy of Sciences, Beijing 100049, China.}
         }

   \date{Received XXXX, 2026; accepted XXX}

  \abstract
   {Linking the optical and radio realizations of the International Celestial Reference System relies on active galactic nuclei whose jet evolution and accretion-disk variability can induce time-dependent radio--optical offsets. Whether the global orientation and glide between the optical and radio frames remain stable across epochs has not previously been tested directly with space-astrometric epoch observations.}
   {We test whether the degree-1 vector spherical harmonic transformation (orientation $\boldsymbol{R}$ and glide $\boldsymbol{G}$) between \textit{Gaia} Data Release~4 (\textit{Gaia} DR4) epoch astrometry and very long baseline interferometry (VLBI) source coordinate time series exhibits statistically significant temporal variations during 2014.6--2020.0.}
   {From $2.00 \times 10^6$ along-scan CCD measurements of 3112 cross-identified quasars and two global S/X-band VLBI coordinate time series (United States Naval Observatory and Paris Observatory), we reconstructed annual positions after unifying Galactic aberration conventions and static alignment to the third realization of the International Celestial Reference Frame (ICRF3). We solved per-window absolute ties and a panel fixed-effects differential model that analytically eliminates static source offsets, incorporating five-quantile noise floors and 2000-replicate cluster bootstrap inference.}
   {Annual absolute ties (11--18\,\uas precision) and source-offset-eliminated differential fits show that global orientation and glide remain consistent with constancy over 2015--2019 ($p_{\mathrm{rot}} = 0.070$--$0.11$, $p_{\mathrm{glide}} \geq 0.65$) across both VLBI series. Decomposition via static ICRF3 demonstrates that a marginal (${\sim}2\sigma$) equatorial shift reflects a discrete 2016--2017 step from altered weak-source weighting after a fourfold VLBI sample expansion rather than continuous rotation, while \textit{Gaia} exhibits only minor scanning-related dipolar jitter.}
   {We detect no significant ($\geq 3\sigma$) temporal instability in the \textit{Gaia} DR4--VLBI tie, bounding total spin to $|\dot{\boldsymbol{R}}| \leq 19$\,\uasyr ($\leq 5.4$\,\uasyr relative to ICRF3) at 95\% confidence. Source-intrinsic jet and accretion-disk variability averages out globally once static offsets and bright-blazar jitter are modeled, validating stationary catalog-level optical--radio alignment across epochs.}


   \maketitle

\section{Introduction}

The International Celestial Reference System \citep[ICRS;][]{Feissel1998} is realized at radio wavelengths by the third International Celestial Reference Frame \citep[ICRF3;][]{Charlot2020} from very long baseline interferometry (VLBI) of extragalactic radio sources, and at optical wavelengths by the \gaia celestial reference frames \citep[\gaia-CRF2, \gaia-CRF3, and \gaia-CRF4;][]{Gaia2016,Gaia2018CRF2,Gaia2022CRF3,Gaia2026DR4}. Maintaining sub-10\,\uas consistency between the two frames across epochs is critical for multi-wavelength astrophysics, deep-space navigation, and Earth orientation monitoring.

Standard catalog-level ties \citep{Mignard2016CRF1,Gaia2022CRF3,Liu2022} compare time-averaged coordinates of common active galactic nuclei (AGNs) assuming stationary relative orientation and dipolar glide. Yet milliarcsecond radio--optical offsets aligned with parsec-scale jets are ubiquitous \citep{Kovalev2017,Xu2025}, and individual AGNs display astrometric jitter from core-shift evolution, jet knot ejection, and accretion-disk flares \citep{FeisselVernier2003,Gattano2018,Lambert2024,Secrest2026}. Evolving VLBI station networks, observing schedules, and space-astrometric scanning geometry can further imprint time-dependent systematics onto epoch realizations \citep{Liu2023,Cigan2024,Zhang2026}. The release of along-scan (AL) epoch astrometry in \gaia Data Release~4 \citep[\gaia DR4; 2014.57--2020.05;][]{Gaia2026DR4,Hernandez2026AGIS}, combined with global VLBI coordinate time series, enables the first direct epoch-resolved test of the optical--radio frame tie. Here we analyze 3112 common quasars against two independent S/X-band VLBI series over 2015--2019.

\begin{figure*}[!t]
   \centering
   \includegraphics[width=\textwidth]{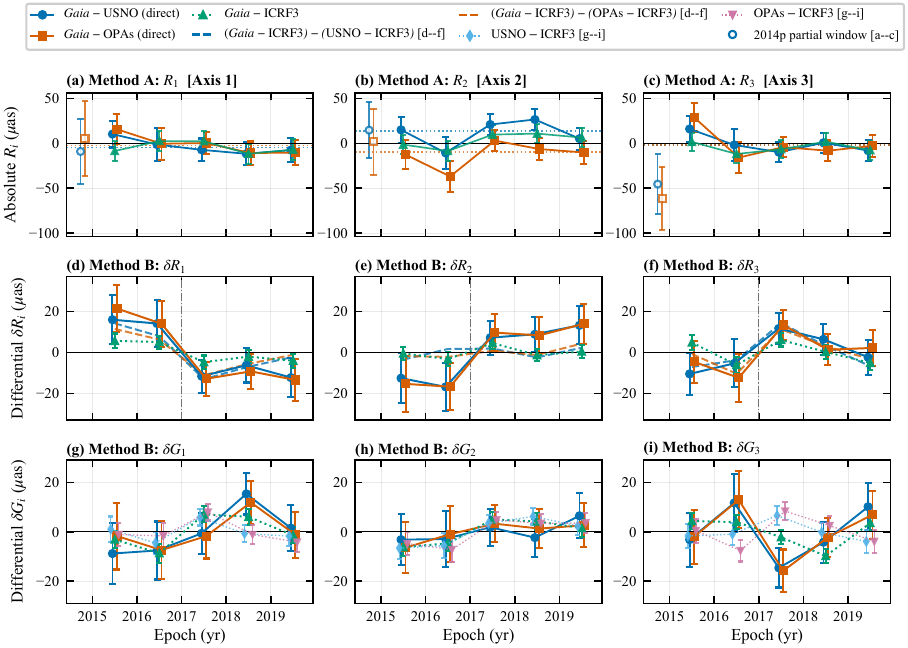}
   \caption{Annual optical--radio link evolution (2014.78--2019.50).
   \textit{(a--c)}~Per-window absolute orientation $R_1, R_2, R_3$ (Method~A; open symbols: partial W2014p; dotted lines: 2015--2019 weighted means).
   \textit{(d--f)}~Differential orientation variations $\delta R_1, \delta R_2, \delta R_3$ from the panel fixed-effects model (Method~B), compared with $(\gaia-\mathrm{ICRF3}) - (\mathrm{VLBI}-\mathrm{ICRF3})$ (dashed) and $\gaia-\mathrm{ICRF3}$ (green dotted); dash-dotted lines mark the 2017.0 VLBA sample expansion.
   \textit{(g--i)}~Differential glide variations $\delta G_1, \delta G_2, \delta G_3$ (Method~B).}
   \label{fig:annual}
\end{figure*}

\section{Data and frame conventions}
\label{sec:data}

\begin{figure}[!t]
   \centering
   \includegraphics[width=\columnwidth]{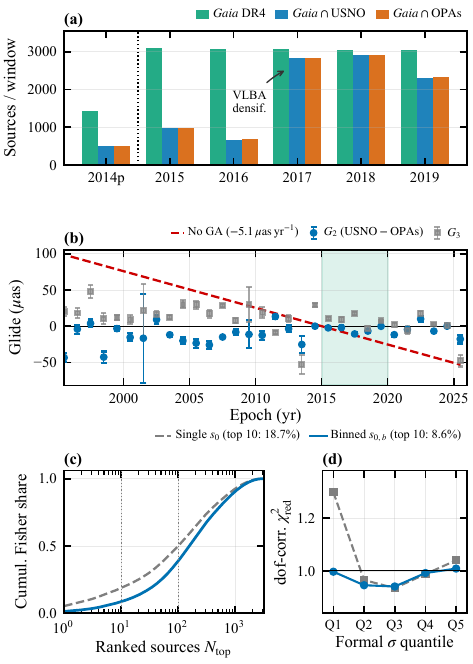}
   \caption{Sample coverage, Galactic aberration (GA) check, and error-model calibration.
   \textit{(a)}~Sources per window for \gaia DR4 and its intersections with USNO and OPAs.
   \textit{(b)}~Annual glide components $G_2$ and $G_3$ from 155\,561 common-day USNO$-$OPAs pairs versus the $-5.1$\,\uasyr $G_2$ slope expected if one series lacked GA modeling (dashed line).
   \textit{(c)}~Cumulative spin Fisher information share for a single global $s_0$ versus our five-quantile $s_{0,b}$, and \textit{(d)}~degrees-of-freedom-corrected $\chi^2_{\mathrm{red}}$ per formal-uncertainty quantile.}
   \label{fig:sample_err}
\end{figure}

From \gaia DR4 epoch astrometry \citep{Gaia2026DR4,Hernandez2026AGIS}, we analyzed 3143 candidate extragalactic targets with astrometric field (AF) CCD AL time series, providing up to nine CCD residuals $w_i \pm \sigma_{\mathrm{AL},i}$ per field-of-view (FoV) transit relative to a J2017.5 reference position $(\alpha_0,\delta_0)$, scan position angle $\theta_i$, AL parallax factor $f_{\parallel,i}$, barycentric epoch $t_i$, and astrometric global iterative solution (AGIS) excess noise $\epsilon_{\mathrm{src}}$. Cross-identifying $(\alpha_0,\delta_0)$ within $100\,\mathrm{mas}$ of ICRF3 S/X \citep[4536 sources, 303 defining;][]{Charlot2020} and the VLBI union yields 3112 quasars (259 defining) totaling $2.00 \times 10^6$ AL measurements ($8$--$1873$ per source, median $607$); 31 targets have no radio match within $100\,\mathrm{mas}$. In \gaia DR3 \citep{Lindegren2021AGIS,Gaia2023DR3}, these 3112 quasars comprise 2262 five-parameter solutions (median $G = 18.60\,\mathrm{mag}$, separation $0.39\,\mathrm{mas}$) and 850 six-parameter pseudocolor solutions (median $G = 19.69\,\mathrm{mag}$, separation $0.76\,\mathrm{mas}$).

For the radio frame, we used two \texttt{Calc/Solve} \citep{Ma1986} global-mode S/X-band coordinate time series \citep{Liu2023,Zhang2026}: the U.S. Naval Observatory quarterly series (USNO; 2026 January release) and the Paris Observatory \texttt{opa2026b} series (OPAs). Both combine four global solutions, each estimating session-wise coordinates for one sky-uniform source quarter while remaining ICRF3 defining sources enforce no-net-rotation. Following \citet{Zhang2026}, retaining positive-definite $2\times 2$ covariances ($|\rho_{\alpha\delta}| < 1$), $n_{\mathrm{delay}} \geq 4$, $\sigma_{\alpha^*},\sigma_\delta \leq 30\,\mathrm{mas}$ ($\sigma_{\alpha^*} = \sigma_\alpha\cos\delta$), ICRF3 offsets $\leq 50\,\mathrm{mas}$, and deduplicating same-day ($\Delta\mathrm{MJD} < 0.1\,\mathrm{d}$) entries leaves 302\,520 records (3116 sources) in USNO and 317\,132 records (3133 sources) in OPAs.

Positional offsets $\dra \equiv \Delta\alpha\cos\delta$ and $\ddec$ are parameterized by the degree-1 vector spherical harmonics (VSH) of \citet{Mignard2012}:
\begin{align}
   \dra &= +R_1\cos\alpha\sin\delta + R_2\sin\alpha\sin\delta - R_3\cos\delta \nonumber\\
        &\quad - G_1\sin\alpha + G_2\cos\alpha, \nonumber\\
   \ddec &= -R_1\sin\alpha + R_2\cos\alpha - G_1\cos\alpha\sin\delta \nonumber\\
         &\quad - G_2\sin\alpha\sin\delta + G_3\cos\delta,
   \label{eq:vsh}
\end{align}
where orientation $\boldsymbol{R}$ satisfies $\boldsymbol{R} = -\boldsymbol{\epsilon}$ relative to the convention of \citet{Gaia2022CRF3} and Table~2 of \citet{Zhang2026}. Fitting Eq.~(\ref{eq:vsh}) to maximum-likelihood (ML) all-epoch mean VLBI catalogs \citep{Cigan2024} against ICRF3 defining sources under the ``555'' filter \citep{Malkin2024} yields $(\boldsymbol{R};\boldsymbol{G}) = (-1.3 \pm 3.2,\,-17.5 \pm 3.2,\,-1.9 \pm 2.9;\,+6.6 \pm 3.1,\,+1.0 \pm 3.1,\,+8.3 \pm 3.1)$\,\uas for USNO ($257$ sources) and $(-7.1 \pm 3.3,\,-11.3 \pm 3.3,\,-4.0 \pm 2.9;\,+40.7 \pm 3.1,\,-0.1 \pm 3.1,\,+0.7 \pm 3.2)$\,\uas for OPAs ($254$ sources). Subtracting these static alignments brings both series onto the ICRF3 axes (including the $+40.7$\,\uas $G_1$ offset in OPAs) without affecting temporal rates.

Galactic aberration (GA) toward $(\alpha_{\mathrm{GC}},\delta_{\mathrm{GC}}) = (266.417^\circ,-29.008^\circ)$ with amplitude $a_{\mathrm{GA}} = 5.8$\,\uasyr (epoch J2015.0; \citealt{MacMillan2019,Charlot2020}) is explicitly removed in OPAs. An empirical VSH test on 155\,561 common-day USNO$-$OPAs pairs over 1996--2025 gives $(\dot{G}_1,\dot{G}_2,\dot{G}_3) = (-0.05 \pm 0.22,\,+0.38 \pm 0.21,\,-0.65 \pm 0.27)$\,\uasyr, excluding an unmodeled GA slope of $(-0.32,\,-5.06,\,-2.81)$\,\uasyr at $>25\sigma$ (Fig.~\ref{fig:sample_err}b) and confirming identical GA modeling in USNO. Since \gaia retains apparent GA \citep{Gaia2021GA,Gaia2026GA}, we subtracted $a_{\mathrm{GA}}(T - 2015.0)$ toward $(\alpha_{\mathrm{GC}},\delta_{\mathrm{GC}})$ from all \gaia window positions.

\begin{table*}[!t]
\caption{Annual absolute orientation parameters (Method~A) and source-offset-eliminated differential variations (Method~B, $\sum_{Y=2015}^{2019} \delta\boldsymbol{R}_Y = \boldsymbol{0}$).}
\label{tab:annual}
\centering
\tiny
\setlength{\tabcolsep}{4.8pt}
\begin{tabular}{l c r r r r r r r}
\hline\hline
\noalign{\smallskip}
Window & $T$ & $N_{\mathrm{used}}/N_{\mathrm{all}}$ & $R_1$ & $R_2$ & $R_3$ & $\delta R_1$ & $\delta R_2$ & $\delta R_3$ \\
 & (yr) & (Method A) & (\uas) & (\uas) & (\uas) & (\uas) & (\uas) & (\uas) \\
\noalign{\smallskip}
\hline
\noalign{\smallskip}
\multicolumn{9}{c}{\textit{\gaia DR4 $-$ USNO (2026 Jan global series)}} \\
W2014p\tablefootmark{a} & 2014.78 &  474 /  502 & $ -9.0 \pm 36.5$ & $+14.8 \pm 31.5$ & $-45.4 \pm 33.7$ & \multicolumn{1}{c}{$\cdots$} & \multicolumn{1}{c}{$\cdots$} & \multicolumn{1}{c}{$\cdots$} \\
W2015  & 2015.50 &  918 /  985 & $+10.3 \pm 15.0$ & $+15.1 \pm 14.5$ & $+16.1 \pm 14.7$ & $+16.0 \pm 11.9$ & $-12.5 \pm 12.3$ & $-10.5 \pm 10.3$ \\
W2016  & 2016.50 &  628 /  668 & $ -1.3 \pm 18.3$ & $-10.7 \pm 17.7$ & $ -1.8 \pm 18.2$ & $+14.1 \pm 11.5$ & $-16.8 \pm 11.8$ & $ -5.3 \pm 11.7$ \\
W2017  & 2017.50 & 2656 / 2838 & $ -7.2 \pm 12.7$ & $+21.0 \pm 12.0$ & $ -9.8 \pm 11.3$ & $-11.6 \pm  8.0$ & $ +7.2 \pm  8.3$ & $+11.7 \pm  7.4$ \\
W2018  & 2018.50 & 2729 / 2904 & $-11.6 \pm 12.7$ & $+26.6 \pm 12.1$ & $ +0.6 \pm 11.3$ & $ -6.3 \pm  8.4$ & $ +8.9 \pm  8.6$ & $ +6.4 \pm  7.5$ \\
W2019  & 2019.50 & 2172 / 2319 & $ -7.5 \pm 13.0$ & $ +5.3 \pm 12.2$ & $ -8.0 \pm 11.8$ & $-12.2 \pm  9.4$ & $+13.3 \pm  9.3$ & $ -2.3 \pm  8.6$ \\
\noalign{\smallskip}
\hline
\noalign{\smallskip}
\multicolumn{9}{c}{\textit{\gaia DR4 $-$ OPAs (\texttt{opa2026b})}} \\
W2014p\tablefootmark{a} & 2014.78 &  477 /  501 & $ +5.3 \pm 41.9$ & $ +1.7 \pm 36.7$ & $-61.5 \pm 35.1$ & \multicolumn{1}{c}{$\cdots$} & \multicolumn{1}{c}{$\cdots$} & \multicolumn{1}{c}{$\cdots$} \\
W2015  & 2015.50 &  925 /  992 & $+15.7 \pm 16.7$ & $-12.5 \pm 16.0$ & $+29.1 \pm 15.8$ & $+21.5 \pm 11.5$ & $-15.3 \pm 13.6$ & $ -4.6 \pm 10.4$ \\
W2016  & 2016.50 &  646 /  684 & $ -0.4 \pm 17.7$ & $-37.0 \pm 17.3$ & $-15.9 \pm 17.5$ & $+14.0 \pm 11.3$ & $-16.7 \pm 11.5$ & $-12.4 \pm 11.7$ \\
W2017  & 2017.50 & 2672 / 2849 & $ +0.4 \pm 12.4$ & $ +3.1 \pm 11.8$ & $ -4.2 \pm 11.3$ & $-12.9 \pm  8.2$ & $ +9.7 \pm  8.9$ & $+13.4 \pm  7.5$ \\
W2018  & 2018.50 & 2734 / 2908 & $-10.8 \pm 12.9$ & $ -6.4 \pm 12.3$ & $ -8.2 \pm 11.4$ & $ -9.2 \pm  8.4$ & $ +8.3 \pm  8.8$ & $ +1.3 \pm  7.6$ \\
W2019  & 2019.50 & 2185 / 2321 & $-10.2 \pm 13.6$ & $-10.2 \pm 12.8$ & $ -2.8 \pm 12.3$ & $-13.4 \pm 10.1$ & $+14.0 \pm  9.7$ & $ +2.2 \pm  8.9$ \\
\noalign{\smallskip}
\hline
\noalign{\smallskip}
\multicolumn{9}{c}{\textit{\gaia DR4 $-$ ICRF3 (static S/X catalog)}} \\
W2015  & 2015.50 & 2874 / 3104 & $ -8.5 \pm 11.1$ & $ -1.4 \pm 10.6$ & $ +1.7 \pm 10.2$ & $ +5.7 \pm  3.6$ & $ -0.5 \pm  3.3$ & $ +4.9 \pm  3.5$ \\
W2016  & 2016.50 & 2868 / 3087 & $ +2.6 \pm 11.3$ & $ -8.5 \pm 10.8$ & $-11.8 \pm 10.4$ & $ +5.1 \pm  3.1$ & $ -3.2 \pm  3.2$ & $ -6.1 \pm  3.8$ \\
W2017  & 2017.50 & 2851 / 3083 & $ +2.4 \pm 11.1$ & $ +9.8 \pm 10.5$ & $ -6.6 \pm 10.0$ & $ -4.7 \pm  3.2$ & $ +4.6 \pm  2.9$ & $ +6.1 \pm  3.2$ \\
W2018  & 2018.50 & 2816 / 3056 & $-11.6 \pm 11.2$ & $+10.9 \pm 10.6$ & $ +1.9 \pm 10.1$ & $ -2.0 \pm  3.3$ & $ -1.3 \pm  3.0$ & $ +0.3 \pm  3.3$ \\
W2019  & 2019.50 & 2823 / 3044 & $ -7.1 \pm 11.5$ & $ +6.5 \pm 10.7$ & $ -7.7 \pm 10.5$ & $ -4.0 \pm  3.5$ & $ +0.5 \pm  3.0$ & $ -5.1 \pm  3.5$ \\
\noalign{\smallskip}
\hline
\end{tabular}
\tablefoot{
In the annual differential fit, Method~B retains $9595/9608$ pairs ($2963$ sources) for \gaia--USNO, $9629/9646$ pairs ($2970$ sources) for \gaia--OPAs, and $15\,329/15\,371$ pairs ($3107$ sources) for \gaia--ICRF3 (Table~\ref{tab:rates} lists counts for the linear-rate fit), quoting $\max(\sigma_{\mathrm{formal}},\sigma_{\mathrm{boot}})$ from $2000$ cluster-bootstrap replicates.
\tablefoottext{a}{Partial window ($2014.57$--$2015.00$; \gaia--ICRF3 Method~A: $+12.8 \pm 22.9,\,-3.7 \pm 19.7,\,-30.4 \pm 19.5$\,\uas for $1343/1441$ sources).}
}
\end{table*}

\begin{table*}[!t]
\caption{Linear spin rates (2015--2019, Method~B), multivariate Wald constancy and rate $p$-values, and 95\% confidence upper limits.}
\label{tab:rates}
\centering
\tiny
\setlength{\tabcolsep}{3.6pt}
\begin{tabular}{l r c c c c c c c c}
\hline\hline
\noalign{\smallskip}
Comparison & $N_{\mathrm{src}} / N_{\mathrm{obs}}$ & $\dot{R}_1$ & $\dot{R}_2$ & $\dot{R}_3$ & $p_{\mathrm{rot}}$ & $p_{\mathrm{glide}}$ & $p_{\mathrm{const}}$ (all / rot / gl) & $U_{95}(|\dot{R}_1|,|\dot{R}_2|,|\dot{R}_3|)$\tablefootmark{a} & $U_{95}(|\dot{\boldsymbol{R}}|)$ \\
 & & (\uasyr) & (\uasyr) & (\uasyr) & (3 dof) & (3 dof) & (24 / 12 / 12 dof) & (\uasyr) & (\uasyr) \\
\noalign{\smallskip}
\hline
\noalign{\smallskip}
\gaia $-$ USNO  & 2963 /  9593 & $-6.7 \pm 4.1$ & $+7.5 \pm 4.3$ & $+1.2 \pm 3.5$ & $0.11$  & $0.65$  & $0.60$ / $0.46$ / $0.59$ & $(13.4,\,14.5,\,7.3)$ & $17.7$ \\
\gaia $-$ OPAs  & 2970 /  9628 & $-8.0 \pm 4.1$ & $+7.4 \pm 4.4$ & $+0.9 \pm 3.7$ & $0.070$ & $0.84$  & $0.54$ / $0.26$ / $0.83$ & $(14.8,\,14.6,\,7.4)$ & $19.3$ \\
\gaia $-$ ICRF3 & 3107 / 15\,328 & $-2.6 \pm 1.3$ & $+0.3 \pm 1.2$ & $-1.4 \pm 1.3$ & $0.15$  & $0.092$ & $0.0024$ / $0.059$ / $0.0027$ & $(4.7,\,2.5,\,3.6)$ & $5.4$ \\
USNO $-$ ICRF3  & 3018 /  9789 & $+1.3 \pm 1.8$ & $-0.5 \pm 2.1$ & $-1.4 \pm 1.4$ & $0.72$  & $0.38$  & $0.010$ / $0.027$ / $0.21$ & $(4.2,\,4.1,\,3.8)$ & $5.9$ \\
OPAs $-$ ICRF3  & 3027 /  9840 & $+1.2 \pm 2.0$ & $-1.0 \pm 2.0$ & $-1.6 \pm 1.5$ & $0.63$  & $0.53$  & $0.14$ / $0.58$ / $0.047$  & $(4.5,\,4.4,\,4.1)$ & $6.2$ \\
\noalign{\smallskip}
\hline
\end{tabular}
\tablefoot{
Glide rates are $(\dot{G}_1,\dot{G}_2,\dot{G}_3) = (+4.3 \pm 4.2,\,+2.1 \pm 3.6,\,+2.6 \pm 4.0)$\,\uasyr (\gaia--USNO) and $(+2.5 \pm 4.1,\,+2.0 \pm 3.6,\,+2.0 \pm 4.0)$\,\uasyr (\gaia--OPAs).
\tablefoottext{a}{Exact 95\% upper bound $\Pr(|\dot{R}_i| \leq U_{95}) = 0.95$; conservative $|\hat{\dot{R}}_i| + 1.96\sigma_i$ bounds are $(14.7, 15.8, 8.1)$ and $(16.1, 16.0, 8.1)$\,\uasyr for USNO and OPAs.}
}
\end{table*}

\section{Annual positions and differential link model}
\label{sec:methods}

We defined partial window W2014p ($2014.57$--$2015.00$, $T = 2014.78$) and five calendar-year windows W2015--W2019 ($[Y, Y+1)$, $T = Y + 0.5$), omitting the 19-day 2020 tail; baseline inference uses W2015--W2019. In each window, \gaia offsets $(\dra_T,\ddec_T)$ were fitted via
\begin{align}
   w_i &= \dra_T\sin\theta_i + \ddec_T\cos\theta_i + \varpi f_{\parallel,i} \nonumber\\
       &\quad + (t_i - T)\bigl(\mu_{\alpha^*}\sin\theta_i + \mu_\delta\cos\theta_i\bigr) + n_i,
   \label{eq:al_model}
\end{align}
weighted by $(\sigma_{\mathrm{AL},i}^2 + \epsilon_{\mathrm{src}}^2)^{-1}$. Our baseline adopts the quasar prior $\varpi = \mu_{\alpha^*} = \mu_\delta = 0$, whereas fixing $(\varpi,\boldsymbol{\mu})$ to \gaia DR3 (propagating $\mathbf{C}_{\mathrm{DR3}}$) serves as a sensitivity check because DR3 proper motions of these quasars are noise-dominated (median $\chi^2/\mathrm{dof} = 0.88$) and overlap 34~months of DR4. After rejecting $|w_i| \geq 100\,\mathrm{mas}$ gross outliers and applying iterative $5\sigma$ median-absolute-deviation clipping at CCD and FoV-transit ($\Delta t > 60\,\mathrm{s}$) levels, windows with $n_{\mathrm{CCD}} \geq 15$, $n_{\mathrm{tr}} \geq 3$, and normal-matrix condition number $\leq 10^8$ were retained. Formal covariances were scaled by the transit-level Birge factor $\max[1, \chi^2_{\mathrm{tr}}/(n_{\mathrm{tr}}-2)]$ (window median if $n_{\mathrm{tr}} < 5$; overall median $1.04$, median CCD $\chi^2_{\mathrm{red}} = 1.02$). Across W2015--W2019, $1.89 \times 10^6$ CCD observations (217\,222 transits) yield 3044--3104 \gaia positions per year with median $\sigma_{\alpha^*} = 0.28$--$0.32\,\mathrm{mas}$ and $\sigma_\delta = 0.25$--$0.29\,\mathrm{mas}$. Annual VLBI positions were formed by ML averaging with per-source 2012--2022 excess noise $s_{\mathrm{ex}}$ (medians $0.176$ and $0.168\,\mathrm{mas}$ for USNO and OPAs) and Birge scaling for $n_{\mathrm{sess}} \geq 3$. Annual VLBI source counts surged from 677--996 in 2015--2016 to 2388--2991 in 2017--2019 (Fig.~\ref{fig:sample_err}a) owing to the Very Long Baseline Array (VLBA) \texttt{UF001}/\texttt{UG002}/\texttt{UG003} S/X-band densification campaigns \citep{Charlot2020,Hunt2021}.

To paired annual offsets $\boldsymbol{d}_{s,Y} = \boldsymbol{\Delta}^{\gaia}_{s,Y} - \boldsymbol{\Delta}^{\mathrm{VLBI}}_{s,Y}$ with covariance $\mathbf{C}_{s,Y} = \mathbf{C}^{\gaia}_{s,Y} + \mathbf{C}^{\mathrm{VLBI}}_{s,Y}$, we applied: (i)~\textit{Method~A}, independent six-parameter VSH fits per window (\textit{Method~A-common} restricts to the 385 USNO / 392 OPAs five-year common sources); (ii)~\textit{Method~B} (primary test), a panel fixed-effects model for sources with $n_s \geq 2$ windows,
\begin{equation}
   \boldsymbol{d}_{s,Y} = \boldsymbol{o}_s + \mathbf{A}_s \boldsymbol{P}_Y + \boldsymbol{\eta}_{s,Y},
   \label{eq:panel}
\end{equation}
where static source-intrinsic radio--optical offsets $\boldsymbol{o}_s$ are eliminated analytically via Schur projection, solving either zero-sum annual variations $\delta\boldsymbol{P}_Y$ ($\sum_{Y=2015}^{2019} \delta\boldsymbol{P}_Y = \boldsymbol{0}$, 24 free parameters) or linear rates $\dot{\boldsymbol{P}}(T_Y - 2017.5)$; and (iii)~\textit{Method~C}, applying Methods~A and B to $\gaia(Y)-\mathrm{ICRF3}$ and $\mathrm{VLBI}(Y)-\mathrm{ICRF3}$ (omitting static ICRF3 errors in Method~B).

Because a single global noise floor leaves the formal uncertainties of bright blazars underestimated by ${\sim}20\%$---allowing ten blazars led by \object{S5 0716+714} and \object{OJ 287} to carry $18.7\%$ of the spin Fisher weight---we binned observations at the $5\%, 20\%, 50\%,$ and $80\%$ quantiles of $\sigma_{s,Y} = [(C_{\alpha^*\alpha^*} + C_{\delta\delta})/2]^{1/2}$ and iteratively solved for non-negative floors $s_{0,b}$ enforcing $\langle X_{s,Y}^2 \rangle_b = 2(1 - 1/n_s)$ ($= 2$ in Method~A), clipping normalized residuals $X_{s,Y} > \kappa = \max(3, \sqrt{2\ln N})$ \citep{Mignard2016CRF1}. In \gaia--USNO Method~B, $s_{0,b} = (67,\,0,\,0,\,0,\,297)$\,\uas equalizes $\chi^2_{\mathrm{red}} \simeq 1$ across all quantiles and lowers the top-10 Fisher share to $8.6\%$ (Fig.~\ref{fig:sample_err}c, d). Uncertainties $\max(\sigma_{\mathrm{formal}},\sigma_{\mathrm{boot}})$ and Wald covariances are derived from $B = 2000$ source-level cluster-bootstrap replicates \citep{Efron1979} that re-run outlier rejection and $s_{0,b}$ estimation per replicate, verified against finite-sample covariance debiasing \citep{Hartlap2007} and Hotelling-$T^2$ calibration ($\Delta p \leq 0.015$).

\begin{figure*}[!t]
   \centering
   \includegraphics[width=\textwidth]{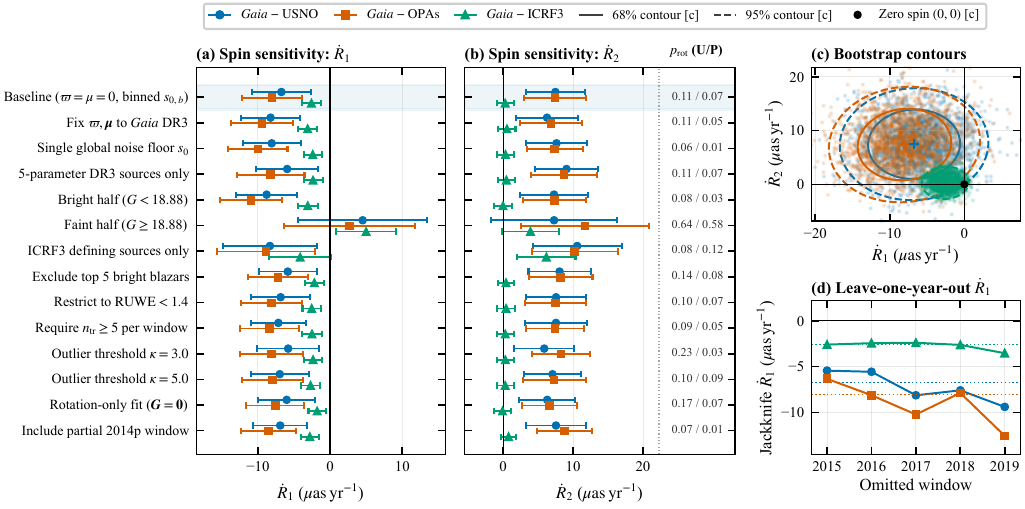}
   \caption{Spin-rate robustness and resampling diagnostics (2015--2019).
   \textit{(a, b)}~Spin rates $\dot{R}_1$ and $\dot{R}_2$ across 14 configurations (right margin of \textit{b}: joint 3-dof $p_{\mathrm{rot}}$ for USNO/OPAs).
   \textit{(c)}~2000-replicate cluster-bootstrap $(\dot{R}_1,\dot{R}_2)$ distribution with 68\% (solid) and 95\% (dashed) ellipses; the black dot marks zero spin.
   \textit{(d)}~Leave-one-window-out jackknife estimates of $\dot{R}_1$.}
   \label{fig:robustness}
\end{figure*}

\section{Results and robustness}
\label{sec:results}

In Method~A (Table~\ref{tab:annual}, Fig.~\ref{fig:annual}a--c), annual orientation and glide components during 2015--2019 have $1\sigma$ uncertainties of $11$--$18$\,\uas and satisfy univariate constancy across all six parameters ($p = 0.21$--$0.85$), with weighted mean orientations $\overline{\boldsymbol{R}} = (-4.6 \pm 6.2,\,+14.1 \pm 5.9,\,-2.0 \pm 5.7)$\,\uas (\gaia--USNO) and $(-2.6 \pm 6.4,\,-9.4 \pm 6.1,\,-1.7 \pm 5.8)$\,\uas (\gaia--OPAs). The stationary ${\sim}23$\,\uas difference in $R_2$ between the two radio series stems from time-invariant systematics among weak non-defining VLBI sources and cancels in differential analyses.

Eliminating static source offsets via Method~B improves annual differential precision to $7.4$--$13.6$\,\uas for \gaia--VLBI and $2.9$--$3.8$\,\uas for \gaia--ICRF3 while rejecting $<0.2\%$ of observations (Tables~\ref{tab:annual} and \ref{tab:rates}, Fig.~\ref{fig:annual}d--i). Multivariate constancy over 2015--2019 is not rejected ($p_{\mathrm{const}} = 0.60$ for USNO, $0.54$ for OPAs). Linear spin fits give $p_{\mathrm{rot}} = 0.11$ (USNO) and $0.070$ (OPAs), and glide rates are consistent with zero ($p_{\mathrm{glide}} = 0.65$ and $0.84$). Method~A-common yields consistent slopes ($\dot{R}_1 = -9.2 \pm 5.5$ and $-9.7 \pm 5.9$\,\uasyr). Cluster-bootstrap errors exceed formal white-noise errors ($3.3$--$3.6$\,\uasyr) by $10\%$--$25\%$, reflecting multi-year intra-source photocenter red noise.

Inspecting the annual trajectories (Fig.~\ref{fig:annual}d, e) shows that the marginal ($1.7\sigma$--$1.9\sigma$) opposite-sign excursions in $\dot{R}_1$ and $\dot{R}_2$ reflect a discrete ${\sim}25$--$29$\,\uas step between 2016.5 and 2017.5 followed by flat behavior ($\leq 6$\,\uas) across 2017--2019, rather than smooth rotation. Comparing direct \gaia--VLBI curves with the algebraic difference $(\gaia-\mathrm{ICRF3}) - (\mathrm{VLBI}-\mathrm{ICRF3})$ separates optical and radio contributions. In $\delta R_1$ (and $\delta R_3$), the decomposition matches the direct tie, combining a mild optical trend ($\dot{R}_1 = -2.6 \pm 1.3$\,\uasyr, $p_{\mathrm{rot}} = 0.15$) with a $+6$ to $+10$\,\uas 2017 step in $\mathrm{VLBI}-\mathrm{ICRF3}$. In $\delta R_2$, however, $(\gaia-\mathrm{ICRF3}) - (\mathrm{VLBI}-\mathrm{ICRF3})$ remains within $\pm 4$\,\uas of zero throughout 2015--2019, proving that the direct $\delta R_2$ jump arises from sample and weighting shifts when the VLBA \texttt{UF001}/\texttt{UG002}/\texttt{UG003} campaigns quadrupled the paired source count from 2017 onward. Single-branch diagnostics further reveal non-monotonic annual glide jitter in $\gaia-\mathrm{ICRF3}$ ($p_{\mathrm{glide,const}} = 0.0027$, amplitude ${\lesssim}15$\,\uas, likely scanning-geometry systematics) and modest rotational scatter in $\mathrm{USNO}-\mathrm{ICRF3}$ ($p_{\mathrm{rot,const}} = 0.027$, versus $0.58$ for OPAs).

Across all sensitivity tests---adopting DR3 $(\varpi,\boldsymbol{\mu})$, using a single global $s_0$, excluding six-parameter DR3 sources, splitting at $G = 18.88\,\mathrm{mag}$, restricting to ICRF3 defining sources or DR3 renormalized unit weight error $\mathrm{RUWE} < 1.4$, dropping the top five blazars, requiring $n_{\mathrm{tr}} \geq 5$, varying $\kappa \in \{3,5\}$, omitting glide, or adding W2014p---$p_{\mathrm{rot}}$ spans $0.066$--$0.64$ (USNO) and $0.010$--$0.58$ (OPAs), never reaching $3\sigma$ ($p = 0.0027$; Fig.~\ref{fig:robustness}a, b). The ${\sim}2\sigma$ $\dot{R}_1$ signal vanishes in the faint half ($G \geq 18.88\,\mathrm{mag}$; $p_{\mathrm{rot}} = 0.58$--$0.64$), and leave-one-year-out jackknife slopes remain stable within $[-5.4,-9.4]$\,\uasyr for USNO (Fig.~\ref{fig:robustness}d).

\section{Conclusions}
\label{sec:conclusions}

Epoch-resolved comparisons between \gaia DR4 and global S/X-band VLBI time series reveal no statistically significant ($\geq 3\sigma$) temporal instability in the optical--radio reference frame tie over 2015--2019, bounding total relative spin to $|\dot{\boldsymbol{R}}| \leq 19$\,\uasyr ($\leq 5.4$\,\uasyr relative to static ICRF3) at 95\% confidence with zero-consistent glide rates. Although individual AGNs exhibit milliarcsecond jet offsets and parsec-scale photocenter variability, these source-intrinsic fluctuations remain spatially incoherent across the sky once static per-source offsets are removed, confirming that stationary catalog-level \gaia--ICRF3 alignments remain valid across epochs for multi-wavelength astrometry and geodesy.

Multi-frame decomposition shows that marginal (${\sim}2\sigma$) equatorial orientation shifts reflect discrete ensemble-weighting changes after post-2017 VLBA weak-source densification rather than continuous rotation, alongside bright-blazar excess jitter in unstratified fits and minor scanning-related optical dipolar jitter. Coupling fixed-effects offset elimination with uncertainty-stratified noise floors suppresses both variable-sample leakage of persistent jet offsets and bright-source overweighting, offering a general framework for sub-\uasyr frame-stability monitoring with \gaia DR5 and the broadband VLBI Global Observing System (VGOS).

\begin{acknowledgements}
This work was supported by the National Key R$\&$D Program of China (Grant No. 2025YFA1614104), the National Natural Science Foundation of China (Grant No. 12673081), the Strategic Priority Research Program of the Chinese Academy of Sciences (Grant No. XDA0350205), the Talent Program of the Shanghai Branch of the Chinese Academy of Sciences (Grant No. CASSHB-QNPD-2023-016), the International Partnership Program of the Chinese Academy of Sciences (Grant No. 018GJHZ2025032FN). This work has made use of data from the European Space Agency (ESA) mission \textit{Gaia} (\href{https://www.cosmos.esa.int/gaia}{https://www.cosmos.esa.int/gaia}), processed by the \textit{Gaia} Data Processing and Analysis Consortium (DPAC, \href{https://www.cosmos.esa.int/web/gaia/dpac/consortium}{https://www.cosmos.esa.int/web/gaia/dpac/consortium}). Funding for the DPAC has been provided by national institutions, in particular the institutions participating in the \textit{Gaia} Multilateral Agreement. This research has made use of the VizieR catalogue access tool and the cross-match service provided by CDS, Strasbourg.
\end{acknowledgements}

\bibliographystyle{aa}
\bibliography{references}

@article{Charlot2020,
  author  = {Charlot, P. and Jacobs, C. S. and Gordon, D. and Lambert, S. and de Witt, A. and B{\"o}hm, J. and Fey, A. L. and Heinkelmann, R. and Skurikhina, E. and Titov, O. and Arias, E. F. and Bolotin, S. and Bourda, G. and Ma, C. and Malkin, Z. and Nothnagel, A. and Mayer, D. and MacMillan, D. S. and Nilsson, T. and Gaume, R.},
  title   = {{The third realization of the International Celestial Reference Frame by very long baseline interferometry}},
  journal = {\aap},
  year    = 2020,
  volume  = {644},
  eid     = {A159},
  pages   = {A159},
  doi     = {10.1051/0004-6361/202038368}
}

@article{Cigan2024,
  author  = {Cigan, P. and Makarov, V. V. and Secrest, N. J. and Gordon, D. and Johnson, M. C. and DiLullo, C.},
  title   = {{Assessment of Very Long Baseline Interferometry Astrometric Quality and Noise Floors from Coordinate Time Series}},
  journal = {\apjs},
  year    = 2024,
  volume  = {274},
  eid     = {28},
  pages   = {28},
  doi     = {10.3847/1538-4365/ad6860}
}

@article{Efron1979,
  author  = {Efron, B.},
  title   = {{Bootstrap Methods: Another Look at the Jackknife}},
  journal = {Ann. Stat.},
  year    = 1979,
  volume  = {7},
  pages   = {1--26}
}

@article{Feissel1998,
  author  = {Feissel, M. and Mignard, F.},
  title   = {{The adoption of ICRS on 1 January 1998: meaning and consequences}},
  journal = {\aap},
  year    = 1998,
  volume  = {331},
  pages   = {L33--L36}
}

@article{FeisselVernier2003,
  author  = {Feissel-Vernier, M.},
  title   = {{Selecting stable extragalactic compact radio sources from the permanent astrogeodetic VLBI program}},
  journal = {\aap},
  year    = 2003,
  volume  = {403},
  pages   = {105--110},
  doi     = {10.1051/0004-6361:20030352}
}

@article{Gaia2016,
  author  = {{Gaia Collaboration} and Prusti, T. and de Bruijne, J. H. J. and Brown, A. G. A. and Vallenari, A. and Babusiaux, C. and Bailer-Jones, C. A. L. and Bastian, U. and Biermann, M. and Evans, D. W. and others},
  title   = {{The Gaia mission}},
  journal = {\aap},
  year    = 2016,
  volume  = {595},
  eid     = {A1},
  pages   = {A1},
  doi     = {10.1051/0004-6361/201629272}
}

@article{Gaia2018CRF2,
  author  = {{Gaia Collaboration} and Mignard, F. and Klioner, S. A. and Lindegren, L. and Hernandez, J. and Bastian, U. and Bombrun, A. and Hobbs, D. and Lammers, U. and Michalik, D. and others},
  title   = {{Gaia Data Release 2. The celestial reference frame (Gaia-CRF2)}},
  journal = {\aap},
  year    = 2018,
  volume  = {616},
  eid     = {A14},
  pages   = {A14},
  doi     = {10.1051/0004-6361/201832916}
}

@article{Gaia2021GA,
  author  = {{Gaia Collaboration} and Klioner, S. A. and Mignard, F. and Lindegren, L. and Bastian, U. and McMillan, P. J. and Hernandez, J. and Hobbs, D. and Ramos-Lerate, M. and Biermann, M. and others},
  title   = {{Gaia Early Data Release 3. Acceleration of the Solar System from Gaia astrometry}},
  journal = {\aap},
  year    = 2021,
  volume  = {649},
  eid     = {A9},
  pages   = {A9},
  doi     = {10.1051/0004-6361/202039734}
}

@article{Gaia2022CRF3,
  author  = {{Gaia Collaboration} and Klioner, S. A. and Lindegren, L. and Mignard, F. and Hernandez, J. and Ramos-Lerate, M. and Bastian, U. and Biermann, M. and Bombrun, A. and de Torres, A. and others},
  title   = {{Gaia Early Data Release 3. The celestial reference frame (Gaia-CRF3)}},
  journal = {\aap},
  year    = 2022,
  volume  = {667},
  eid     = {A148},
  pages   = {A148},
  doi     = {10.1051/0004-6361/202243483}
}

@article{Gaia2023DR3,
  author  = {{Gaia Collaboration} and Vallenari, A. and Brown, A. G. A. and Prusti, T. and de Bruijne, J. H. J. and Arenou, F. and Babusiaux, C. and Biermann, M. and Creevey, O. L. and Ducourant, C. and others},
  title   = {{Gaia Data Release 3. Summary of the content and survey properties}},
  journal = {\aap},
  year    = 2023,
  volume  = {674},
  eid     = {A1},
  pages   = {A1},
  doi     = {10.1051/0004-6361/202243940}
}

@article{Gaia2026DR4,
  author  = {{Gaia Collaboration} and Brown, A. G. A. and others},
  title   = {{Gaia Data Release 4. Content and properties}},
  journal = {\aap},
  year    = 2026,
  note    = {in press}
}

@article{Gaia2026GA,
  author  = {{Gaia Collaboration} and Klioner, S. A. and others},
  title   = {{Gaia Data Release 4. Global patterns in the quasar proper motions}},
  journal = {\aap},
  year    = 2026,
  note    = {in press}
}

@article{Gattano2018,
  author  = {Gattano, C. and Lambert, S. B. and Le Bail, K.},
  title   = {{Extragalactic radio source stability and VLBI celestial reference frame: insights from the Allan standard deviation}},
  journal = {\aap},
  year    = 2018,
  volume  = {618},
  eid     = {A80},
  pages   = {A80},
  doi     = {10.1051/0004-6361/201833430}
}

@article{Hernandez2026AGIS,
  author  = {Hern{\'a}ndez, J. and others},
  title   = {{Gaia Data Release 4. The astrometric solution}},
  journal = {\aap},
  year    = 2026,
  note    = {in press}
}

@article{Hunt2021,
  author  = {Hunt, L. R. and Johnson, M. C. and Cigan, P. J. and Gordon, D. and Spitzak, J.},
  title   = {{Imaging Sources in the Third Realization of the International Celestial Reference Frame}},
  journal = {\aj},
  year    = 2021,
  volume  = {162},
  eid     = {121},
  pages   = {121},
  doi     = {10.3847/1538-3881/ac135f}
}

@article{Hartlap2007,
  author  = {Hartlap, J. and Simon, P. and Schneider, P.},
  title   = {{Why your model parameter confidences might be too optimistic. Unbiased estimation of the inverse covariance matrix}},
  journal = {\aap},
  year    = 2007,
  volume  = {464},
  pages   = {399--404},
  doi     = {10.1051/0004-6361:20066170}
}

@article{Kovalev2017,
  author  = {Kovalev, Y. Y. and Petrov, L. and Plavin, A. V.},
  title   = {{VLBI-Gaia offsets favor parsec-scale jet direction in active galactic nuclei}},
  journal = {\aap},
  year    = 2017,
  volume  = {598},
  eid     = {L1},
  pages   = {L1},
  doi     = {10.1051/0004-6361/201630031}
}

@article{Lambert2024,
  author  = {Lambert, S. and Secrest, N. J.},
  title   = {{Photometric variability and astrometric stability of active galactic nuclei}},
  journal = {\aap},
  year    = 2024,
  volume  = {684},
  eid     = {A93},
  pages   = {A93},
  doi     = {10.1051/0004-6361/202348731}
}

@article{Lindegren2021AGIS,
  author  = {Lindegren, L. and Klioner, S. A. and Hern{\'a}ndez, J. and Bombrun, A. and Ramos-Lerate, M. and Steidelm{\"u}ller, H. and Bastian, U. and Biermann, M. and de Torres, A. and Gerlach, E. and others},
  title   = {{Gaia Early Data Release 3. The astrometric solution}},
  journal = {\aap},
  year    = 2021,
  volume  = {649},
  eid     = {A2},
  pages   = {A2},
  doi     = {10.1051/0004-6361/202039709}
}

@article{Liu2022,
  author  = {Liu, N. and Lambert, S. B. and Arias, E. F. and Liu, J.-C. and Zhu, Z.},
  title   = {{Evaluation of the global systematics between Gaia-CRF3 and ICRF3}},
  journal = {\aap},
  year    = 2022,
  volume  = {659},
  eid     = {A75},
  pages   = {A75},
  doi     = {10.1051/0004-6361/202141792}
}

@inproceedings{Liu2023,
  author    = {Liu, N. and Lambert, S. and Arias, F. and Liu, J.-C. and Zhu, Z.},
  title     = {{Comparison of radio source coordinate time series between global and session-wise solutions}},
  booktitle = {International VLBI Service for Geodesy and Astrometry 2022 General Meeting Proceedings},
  editor    = {Armstrong, K. L. and Behrend, D. and Baver, K. D.},
  year      = 2023,
  pages     = {298--302}
}

@article{Ma1986,
  author  = {Ma, C. and Clark, T. A. and Ryan, J. W. and Herring, T. A. and Shapiro, I. I. and Corey, B. E. and Hinteregger, H. F. and Rogers, A. E. E. and Whitney, A. R. and Knight, C. A.},
  title   = {{Radio-source positions from VLBI}},
  journal = {\aj},
  year    = 1986,
  volume  = {92},
  pages   = {1020--1029},
  doi     = {10.1086/114232}
}

@article{MacMillan2019,
  author  = {MacMillan, D. S. and Fey, A. L. and Gipson, J. M. and Gordon, D. and Jacobs, C. S. and Kr{\'a}sn{\'a}, H. and Lambert, S. B. and Malkin, Z. and Titov, O. and Wang, G. and Xu, M. H.},
  title   = {{Galactocentric acceleration in VLBI analysis. Findings of IVS WG8}},
  journal = {\aap},
  year    = 2019,
  volume  = {630},
  eid     = {A93},
  pages   = {A93},
  doi     = {10.1051/0004-6361/201935379}
}

@article{Malkin2024,
  author  = {Malkin, Z.},
  title   = {{On Outlier Rejection in Celestial Reference Frame Comparisons}},
  journal = {\aj},
  year    = 2024,
  volume  = {167},
  eid     = {229},
  pages   = {229},
  doi     = {10.3847/1538-3881/ad344a}
}

@article{Mignard2012,
  author  = {Mignard, F. and Klioner, S.},
  title   = {{Analysis of astrometric catalogues with vector spherical harmonics}},
  journal = {\aap},
  year    = 2012,
  volume  = {547},
  eid     = {A59},
  pages   = {A59},
  doi     = {10.1051/0004-6361/201219927}
}

@article{Mignard2016CRF1,
  author  = {Mignard, F. and Klioner, S. and Lindegren, L. and Bastian, U. and Bombrun, A. and Hern{\'a}ndez, J. and Hobbs, D. and Lammers, U. and Michalik, D. and Ramos-Lerate, M. and others},
  title   = {{Gaia Data Release 1. Reference frame and optical properties of ICRF sources}},
  journal = {\aap},
  year    = 2016,
  volume  = {595},
  eid     = {A5},
  pages   = {A5},
  doi     = {10.1051/0004-6361/201629525}
}

@article{Secrest2026,
  author  = {Secrest, N. J. and Lambert, S.},
  title   = {{Realizing a more stable celestial reference frame through blazars}},
  journal = {\aap},
  year    = 2026,
  volume  = {706},
  eid     = {A342},
  pages   = {A342}
}

@article{Xu2025,
  author  = {Xu, M. H. and Charlot, P.},
  title   = {{Impact of radio source structure on VLBI astrometric positions from quad-band observations}},
  journal = {\aj},
  year    = 2025,
  volume  = {169},
  eid     = {173},
  pages   = {173}
}

@article{Zhang2026,
  author  = {Zhang, X.-X. and Liu, N. and Lambert, S. B. and Le Bail, K. and Kr{\'a}sn{\'a}, H. and Titov, O. and Karbon, M. and Nilsson, T. and Zhu, Z. and Liu, J.-C. and others},
  title   = {{Consistency and precision of very long baseline interferometry source coordinate time series}},
  journal = {\aap},
  year    = 2026,
  note    = {in press [\arxiv{2609.13681}]}
}

\end{document}